\documentclass[9pt,conference]{IEEEtran}
\usepackage[T1]{fontenc}
\usepackage{amsmath,amsfonts,pifont}
\usepackage{graphicx,xcolor,colortbl}
\usepackage{tabularx,booktabs,multirow}
\usepackage{enumitem,xspace,flushend}
\usepackage[letterpaper,twoside,head=13pt,includeheadfoot,columnsep=2pc,
            top=34pt,bottom=40pt,left=45pt,right=45pt,
            marginparwidth=2pc,heightrounded]{geometry}
\usepackage{caption}
\usepackage{microtype}
\usepackage{hyperref}
\definecolor{citecolor}{RGB}{34,139,34}
\hypersetup{colorlinks,linkcolor=red,citecolor=citecolor,urlcolor=blue,
            pdftitle={FABLE: Learning 3D Fabrication Physics for Fabrication-Native Photonics},pdfauthor={Hongjian Zhou, Haoyu Yang, Tianle Xu, Irtiza Shadab, Nicholas Gangi, Zhaoran (Rena) Huang, Jiaqi Gu}}

\newcolumntype{Y}{>{\centering\arraybackslash}X}

\newcommand{\name}{\texttt{FABLE}\xspace}
\renewcommand{\vec}[1]{\boldsymbol{#1}}
\DeclareMathOperator*{\argmax}{argmax}
\setlist[itemize]{leftmargin=*}
\title{FABLE: Learning 3D Fabrication Physics\\for Fabrication-Native Photonics}
\author{\parbox{\textwidth}{\centering
\fontfamily{LinuxLibertineT-TLF}\fontsize{11}{14}\selectfont
Hongjian Zhou\textsuperscript{1},
Haoyu Yang\textsuperscript{3},
Tianle Xu\textsuperscript{2},
Irtiza Shadab\textsuperscript{2},
Nicholas Gangi\textsuperscript{2},
Zhaoran (Rena) Huang\textsuperscript{2},
Jiaqi Gu\textsuperscript{1,$\dagger$}\\
\textsuperscript{1}Arizona State University \quad
\textsuperscript{2}Rensselaer Polytechnic Institute \quad
\textsuperscript{3}NVIDIA Corporation \\
\textsuperscript{$\dagger$}jiaqigu@asu.edu
}}

\begin{document}
\pagestyle{plain}
\expandafter\def\expandafter\normalsize\expandafter{%
    \normalsize%
    \setlength\abovedisplayskip{0pt}%
    \setlength\belowdisplayskip{7pt}%
    \setlength\abovedisplayshortskip{-8pt}%
    \setlength\belowdisplayshortskip{2pt}%
}
\maketitle
\begin{abstract}
\label{abstract}
Photonic integrated circuits (PICs) are highly sensitive to post-fabrication three-dimensional (3D) geometry, yet existing design-for-manufacturability (DFM) methods largely rely on two-dimensional (2D) lithography models or simplified etching approximations that fail to capture complex pattern-dependent 3D fabrication distortions.
Rigorous physics-based process simulation resolves detailed 3D profiles, but its prohibitive runtime and non-differentiable updates prevent its direct use in iterative optimization and yield evaluation.
We present \name, a physics-guided 3D fabrication learning framework for fabrication-native photonic design automation.
\name leverages rigorous virtual lithography, resist, and etching simulations as a physics teacher to generate fully observable, registered, variation-controlled 3D synthetic data that supervise a fast, differentiable 3D fabrication digital twin.
By combining explicit optical diffraction physics with structured, physics-anchored 2D-to-3D neural etch modeling, \name achieves high geometry prediction accuracy, strong generalization across pattern contexts, and faithful mask-to-geometry sensitivities.
This enables end-to-end 3D inverse fabrication (3D IFT) for mask compensation and 3D fabrication-aware inverse design (3D FAID) within a unified framework.
Across $220\,\text{nm}$ Si and $600\,\text{nm}$ SiN platforms, \name reduces 3D geometry prediction error by up to $95.6\%$ over commercial layer-construction models and $39.8\%$ to $79.2\%$ over 3D neural baselines, while reducing post-fab 3D error by $21.1\%$ in 3D IFT to restore photonic design intent.

\end{abstract}

\section{Introduction}
\label{sec:Introduction}
\begin{figure}[!t]
    \centering
    \includegraphics[width=\columnwidth]{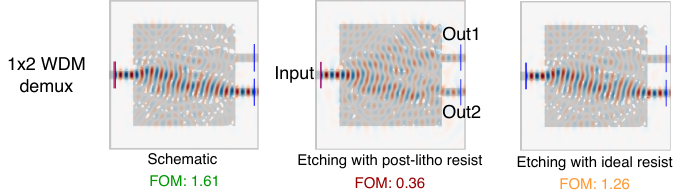}
    \caption{Optical fields and FoMs of a $1\times2$ WDM demultiplexer:
    schematic design, etching with post-lithography resist, and etching
    with ideal resist. Etching degrades performance even with ideal resist.}
    \vspace{-10pt}
    \label{fig:wdm_fabrication_motivation}
\end{figure}

Photonic integrated circuits (PICs) are emerging as a promising hardware platform for optical communication, computing, and sensing~\cite{NP_JLT2024_Ning,NP_arxiv2022_RizzoFabricationRobust}.
Unlike digital electronic circuits, photonic devices manipulate continuous optical fields through propagation, interference, and coupling, making their functionality highly sensitive to the three-dimensional (3D) distribution of materials and interfaces.
While photonic devices are designed using 3D electromagnetic (EM) simulations, their physical realization transfers planar lithographic masks into 3D structures through resist processing and etching.
These fabrication processes introduce sidewall taper, undercut, thickness and etch-depth variations, and surface roughness that alter optical confinement, effective indices, coupling strengths, and scattering losses~\cite{probst2025nonvertical,NP_arxiv2022_RizzoFabricationRobust,NP_Sensors2015_TroiaVernier,NP_MSEB2012_FursenkoRoughness}.
Consequently, even a design with ideal simulated performance can suffer substantial post-fabrication degradation when its manufactured 3D geometry deviates from the nominal design.
Figure~\ref{fig:wdm_fabrication_motivation} illustrates this sensitivity: the WDM FoM drops from 1.61 to 0.36 after fabrication. Even with ideal resist, etching reduces it to 1.26, highlighting the need to model both lithography and etching when predicting optical performance.
As photonic integration scales toward denser and more complex circuits, photonic design-for-manufacturability (DFM) must transition from planar pattern compensation toward fabrication-native photonic design that directly accounts for the final 3D structure and its optical functionality.

\begin{figure*}[t]
    \centering
    \includegraphics[width=0.9\textwidth]{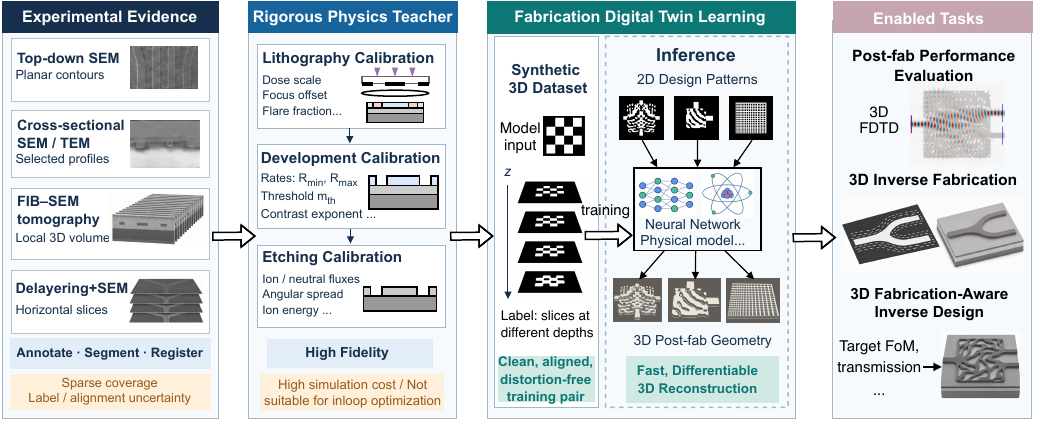}
    \caption{\small Overview of \name for fabrication-native photonic design.
    Experimental evidence guides calibration of rigorous lithography,
    resist-development, and etching models to generate aligned 3D training data.
    The learned physics--neural digital twin provides fast, differentiable
    prediction of post-fabrication geometries for optical performance evaluation,
    3D inverse fabrication, and 3D fabrication-aware inverse design.}
    \label{fig:framework}
\end{figure*}

Recent advances in photonic DFM, including fabrication-aware inverse design, learning-based lithography modeling, photonics-informed inverse lithography~\cite{zhou2026prismphotonicsinformedinverselithography}, and sidewall-aware topology optimization~\cite{probst2025nonvertical}, have improved manufacturability but face three fundamental challenges in extending photonic design toward accurate, scalable 3D fabrication modeling.
\noindent\ding{202}~\textbf{Limited fidelity of simplified fabrication models:}
Existing lithography models primarily predict 2D resist patterns, while 3D geometry is often approximated using prescribed sidewall angles, uniform etch biases, or depth interpolation (e.g., Ansys LayerBuilder~\cite{AnsysLayerBuilder}).
These approximations miss pattern-dependent 3D fabrication distortions, where even small geometric errors in optically sensitive regions can substantially alter device functionality~\cite{zhou2026prismphotonicsinformedinverselithography,NP_APLEngineering_Park}.
\noindent\ding{203}~\textbf{Scarce and incomplete 3D fabrication supervision:}
Learning from experimental metrology is hindered by costly fabrication, sparse process coverage, and limited 3D observability.
Top-down SEM cannot resolve buried profiles, while cross-sectional metrology is destructive and spatially sparse, with costly annotation and registration that further constrain reliable 3D training data.
\noindent\ding{204}~\textbf{Lack of optimization-ready 3D fabrication models:}
Rigorous process simulation captures detailed 3D fabrication physics but is too costly and non-differentiable for iterative design optimization and yield evaluation.
Neural surrogates offer fast, differentiable predictions, but geometric accuracy alone does not ensure reliable design sensitivities for inverse optimization.

In this work, we present \name, a physics-guided 3D fabrication learning framework for fabrication-native photonic design automation (Fig.~\ref{fig:framework}).
\name leverages rigorous lithography, resist development, and etching simulations as a physics teacher to generate high-fidelity, fully registered 3D training data.
A hybrid physics-neural digital twin combines explicit optical diffraction physics with structured 3D etch learning to accurately predict post-fabrication geometry with differentiable design sensitivities.
\name enables 3D inverse fabrication (IFT) and fabrication-aware inverse design (FAID), advancing photonic DFM from planar pattern correction toward functionality-driven 3D optimization.

Our main contributions are summarized as follows:
\begin{itemize}
    \item \textbf{Physics-guided learning for 3D fabrication-native photonic DFM.}
    We establish a unified framework that distills rigorous virtual fabrication physics into a fast, differentiable 3D fabrication digital twin, enabling 3D inverse fabrication (IFT), fabrication-aware inverse design (FAID), and yield-aware photonic optimization.

    \item \textbf{Hybrid physics-neural 3D fabrication digital twin.}
    We develop an efficient, high-fidelity model that combines explicit optical diffraction physics with structured neural etch modeling to predict pattern-dependent, depth-resolved post-fabrication geometry through physics-anchored sidewall representations and learned 3D corrections.

    \item \textbf{3D fabrication-native photonic inverse optimization.}
    We integrate the differentiable fabrication twin into 3D inverse fabrication (IFT) and fabrication-aware inverse design (FAID) to jointly optimize mask geometry and photonic functionality against their predicted post-fabrication 3D structures.

    \item \textbf{High-fidelity 3D fabrication prediction and functional recovery.}
    Across Si and SiN platforms, \name reduces 3D geometry prediction error by up to 95.6\% over compact models and 79.2\% over neural baselines, while virtual-fab-verified 3D IFT reduces volumetric error by 21.1\% and restores degraded optical functionality, advancing toward first-time-success photonic design.

\end{itemize}

\section{Preliminaries}
\label{sec:Preliminaries}

\subsection{Photonic Fabrication Modeling}
Virtual fabrication predicts the transformation of a planar mask into a 3D material structure through coupled lithography, resist development, and etching processes (Fig.~\ref{fig:framework}).
Process models are calibrated against measured contours and profiles to reproduce fabrication behavior under specified process conditions.

\textbf{Lithography} models optical diffraction and projection imaging to predict the exposure intensity from a mask~\cite{DFM_B2008_Mack}.
The sum-of-coherent-systems (SOCS) approximation accelerates repeated imaging evaluations using a compact set of coherent kernels~\cite{Rosenbluth2004SOCS}.
\textbf{Resist development} converts the exposure distribution into a resist profile through exposure-dependent dissolution, with physical and lumped-parameter models offering different fidelity-cost tradeoffs~\cite{Mack1987Development,Mack1986LumpedModel}.
\textbf{Etching} transfers the resist pattern into the device layer through particle transport, surface reactions, and evolving material interfaces~\cite{Belen2005SF6O2,Reiter2025ViennaPS}.
Compact etch models approximate the resulting profiles using simplified geometric representations to reduce simulation cost~\cite{Filipovic2023CompactEtching}.

Although rigorous process simulation can resolve complex 3D fabrication effects, its computational cost and non-differentiable updates limit direct integration into iterative photonic optimization.

\subsection{Pattern Correction and Fabrication-Aware Photonic Design}
Optical proximity correction (OPC) and inverse lithography technology (ILT) compensate for lithographic distortions through mask adjustment and inverse imaging~\cite{OPC_PHD1998_Cobb,OPC_TIP2007_Poonawala}.
Etch proximity correction (EPC) compensates for pattern-dependent etch bias, including through a neural model that predicts local bias from geometric and optical features~\cite{Shim2016EPC}.
These correction methods primarily target geometric pattern fidelity.

Fabrication-aware photonic design incorporates manufacturing effects into optical optimization through morphological process variations~\cite{Hammond2021Photonic}, lithography-aware shape optimization~\cite{Khan2024FAID}, photonics-informed inverse lithography~\cite{zhou2026prismphotonicsinformedinverselithography}, and nonvertical sidewall modeling~\cite{probst2025nonvertical}.
However, these approaches do not provide an efficient, differentiable model of the coupled lithography, resist, and etching processes that resolves pattern-dependent 3D geometry throughout the device layer.
This missing capability motivates fabrication-native photonic design based on the predicted manufactured 3D structure.

\section{Proposed FABLE Framework}
\label{Sec:method}

\subsection{Problem Formulation and Framework Overview}
Fabrication-native photonic design seeks a planar mask $M$ whose
fabricated 3D geometry delivers the desired optical performance.
For a fixed material stack and process recipe $\vec p_0$, the calibrated
virtual fab maps $M$ to $G=\mathcal F_{\vec\phi^\star}(M,\vec p_0)$,
where $\vec\phi^\star$ denotes calibrated process parameters. The design
objective is
\begin{equation}
 M^\star=\argmax_{M\in\mathcal M}
 \mathcal P\!\left(\mathcal F_{\vec\phi^\star}(M,\vec p_0)\right),
 \label{eq:fabrication_native_design}
\end{equation}
where $\mathcal P$ evaluates optical performance and $\mathcal M$ is
the design-rule-compliant mask space. We represent $G$ by a material-fraction
volume $S=\{S_k\}_{k=1}^D\in[0,1]^{D\times H\times W}$, where slice
$S_k$ corresponds to physical depth $z_k$ and $H\times W$ is the lateral
grid. \name learns a differentiable predictor $\widehat S=f_{\vec\theta}(M)$
from virtual-fab references, enabling mask optimization without repeated
rigorous process simulation. The fixed recipe isolates layout-dependent
fabrication behavior. Continuous fractions retain partially occupied
boundary cells, with all slices registered to the lateral grid used for
optical evaluation.

\subsection{Physics-Guided Resist-to-3D Reconstruction}
\label{sec:fable_model}
\begin{figure}[t]
    \centering
    \includegraphics[width=\columnwidth]{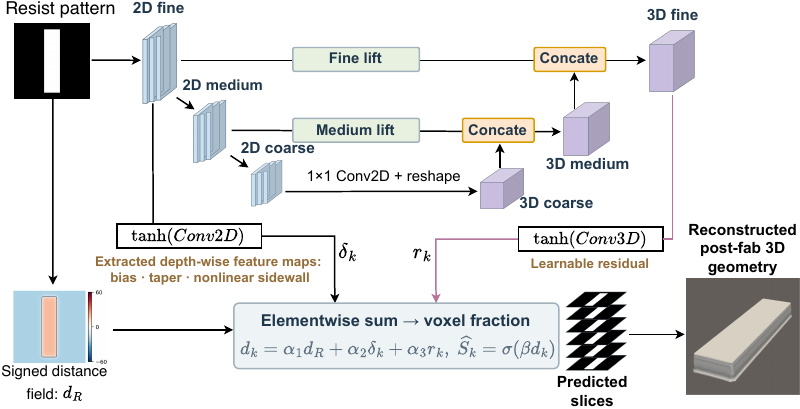}
    \caption{Trainable etch architecture of \name.
    Multiscale 2D resist features are lifted and concatenated with 3D decoder
    features at matching scales. A resist-anchored contour profile and
    depth-local residual predict the post-etch material-fraction volume.}
    \label{fig:physics_guided_etching_architecture}
\end{figure}

Figure~\ref{fig:physics_guided_etching_architecture} combines learned
2D-to-3D feature lifting, a shared contour profile, and a depth-local
residual. A fixed frontend $\mathcal H$ generates the 2D resist pattern
$R=\mathcal H(M)$ using 50-mode Hopkins/SOCS imaging and a smooth resist
projection~\cite{Chen2024TorchLitho}. The trainable etch model
$g_{\vec\theta}$ completes the cascade
$f_{\vec\theta}(M)=g_{\vec\theta}(\mathcal H(M))$; only the etch-model
parameters $\vec\theta$ are learned.

\subsubsection{Multiscale Encoding and Depth Lifting}
The 2D encoder extracts fine, medium, and coarse features $E_f,E_m,E_c$
from $R$, capturing both boundary detail and pattern-density context.
At each scale, a $1\times1$ convolution projects channels into depth
planes, which are reshaped into 3D features. Coarse features initialize
the volume; subsequent decoder stages trilinearly upsample it and
concatenate the lifted medium and fine skip features along the channel
axis. Further 3D convolutions couple neighboring depths and refine the
final feature volume $Z_f$ at the $D$ output depths.
Fine features preserve narrow gaps, while coarse context distinguishes
dense and isolated neighborhoods with different etch loading. Lifted
skip features retain the lateral resolution needed for fine interfaces.
For $E_s\in\mathbb R^{C_s\times H_s\times W_s}$, the projection
produces $C'_sD_s$ channels and reshapes them into
$\mathcal T_s(E_s)\in\mathbb R^{C'_s\times D_s\times H_s\times W_s}$,
where $H_s,W_s$ are lateral grid dimensions, $C_s,C'_s$ are channel
counts, and $D_s$ is latent depth. Medium and fine decoding follow
\begin{equation}
 Z_s=\Psi_s\!\left(\operatorname{cat}_C
 [\uparrow Z_{s^-},\mathcal T_s(E_s)]\right),\quad s\in\{m,f\},
 \label{eq:fable_depth_lifting}
\end{equation}
where $s^-$ denotes the preceding coarser scale, $\uparrow$ is
trilinear upsampling, $\operatorname{cat}_C$ concatenates channels,
and $\Psi_s$ refines the combined features with 3D convolutions.
The final depth count is $D_f=D$, yielding one aligned material-fraction
slice per physical depth.

\subsubsection{Resist-Anchored Contour and Local Residual}
The resist signed-distance field $d_R(x,y)$, positive inside protected
regions, anchors the reconstructed boundaries. A 2D head on $E_f$
predicts spatially varying bias $b$, taper $t$, and bowing $q$, while
a 3D head on $Z_f$ predicts local displacement $r_k$ at each depth.
With normalized depth $\zeta_k=z_k/h$ for film thickness $h$, the output is
\begin{equation}
 \begin{aligned}
 \delta_k&=b+t\zeta_k+4q\zeta_k(1-\zeta_k),\\
 d_k&=\alpha_1d_R+\alpha_2\delta_k+\alpha_3r_k,\\
 \widehat S_k&=\sigma(\beta d_k).
 \end{aligned}
 \label{eq:fable_depth_residual}
\end{equation}
Here $\sigma$ is the sigmoid and spatial coordinates are implicit.
The bias shifts the contour, taper changes its width linearly with depth,
and bowing permits curvature. Both heads use bounded \texttt{tanh} outputs;
their displacement scales are absorbed into the fields, with
$\alpha_1=\alpha_2=\alpha_3=1$ and inverse-length scale $\beta>0$.
Thus $\widehat S_k$ retains partially occupied interface cells while
preserving correspondence with the resist geometry.
The bowing basis vanishes at both endpoints and peaks at mid-depth,
allowing curvature independently of the bias and taper terms.
Because $b$, $t$, and $q$ vary laterally, the contour branch can describe
pattern-dependent boundary evolution across the layout. The residual
then adds depth-specific corrections for local profiles that this shared
basis cannot express.

\subsubsection{Virtual-Fabrication Supervision}
Abbe lithography and ViennaPS etching generate registered reference
volumes $S$. Training minimizes voxel-wise mean squared error (MSE)
between $\widehat S$ and $S$ over all supervised voxels and depths. Input patches
include surrounding context, but only their central regions contribute
to the loss. Source layouts are split before patch extraction, and
separate models are trained for the Si and SiN recipes. The imaging
frontend remains fixed and receives.

\subsection{Mask-Rule Constraints}
\label{sec:fable_design_rules}
Mask-rule-check (MRC) constraints use morphological opening $\mathcal O_a$
and closing $\mathcal C_a$ with physical rule size $a$ to measure minimum-feature and minimum-space
violations by $c_o(M)=M-\mathcal O_a(M)$ and
$c_c(M)=\mathcal C_a(M)-M$.
Residuals are evaluated only within the optimized mask region, with surrounding ports fixed.
For $N_M$ optimized pixels, IFT uses the penalty $\mathcal R_{\mathrm{mrc}}=(\|c_o\|_2^2+\|c_c\|_2^2)/N_M$.
FAID uses the augmented Lagrangian method (ALM) with
\begin{equation}
 \mathcal A_\rho(M,\boldsymbol\lambda)=\frac{1}{N_M}
 \sum_{s\in\{o,c\}}\left[
 \langle\boldsymbol\lambda_s,c_s(M)\rangle+
 \frac{\rho}{2}\|c_s(M)\|_2^2\right],
 \label{eq:fable_alm}
\end{equation}
where $\rho>0$ and $\boldsymbol\lambda_o,\boldsymbol\lambda_c$ are
pixelwise multiplier maps initialized to zero. Mask updates hold these
maps fixed; subsequent dual updates use
$\boldsymbol\lambda_s\leftarrow\boldsymbol\lambda_s+\rho c_s(M)$.
Persistent violations therefore receive increasing local penalties.
Opening identifies narrow features removed by the rule-sized element,
while closing identifies gaps filled by it. Their separate residuals
preserve the spatial locations of the two violation types.

\subsection{3D Inverse Fabrication: From Target Volume to Mask}
\label{sec:fable_ift}
Given a target material-fraction volume $S^\star$, 3D IFT updates mask
variables $u$, parameterizing the relaxed mask $M(u)$, to minimize
\begin{equation}
 \mathcal L_{\mathrm{3D}}(u)=\frac{1}{DHW}
 \left\|f_{\vec\theta}(M(u))-S^\star\right\|_F^2.
 \label{eq:fable_ift}
\end{equation}
The Frobenius norm sums over all voxels. The frozen twin propagates
gradients through the etch model and fixed imaging stage to the mask;
$\mathcal R_{\mathrm{mrc}}$ regularizes the mask during optimization.
Matching the complete volume constrains depth-dependent sidewalls that
a single-plane 2D objective leaves unspecified. The resulting mask is
$M_{\mathrm{IFT}}=M(u_{\mathrm{IFT}}^\star)$, where
$u_{\mathrm{IFT}}^\star$ denotes the optimized mask variables.

\subsection{3D Fabrication-Aware Inverse Design}
\label{sec:fable_faid}
FAID directly optimizes the optical response of the predicted fabricated
geometry. The WDM comparison initializes $M(u)$ from either the original
design or an ILT-corrected mask $M_{\mathrm{ILT}}$. Let $\mathcal E$
map material fractions to the EM permittivity grid and
$\mathcal J_{\mathrm{EM}}$ denote the optical loss associated with
$\mathcal P$, such as negative desired-port transmission. At epoch $e$, we minimize
\begin{equation}
 \mathcal L_{\mathrm{FAID}}^{(e)}(u)=
 \mathcal J_{\mathrm{EM}}\!\left(\mathcal E(f_{\vec\theta}(M(u)))\right)
 +\chi_e\mathcal A_\rho(M(u),\boldsymbol\lambda).
 \label{eq:fable_faid}
\end{equation}
The twin remains frozen. We use 25 optical-only epochs ($\chi_e=0$)
followed by 20 ALM epochs ($\chi_e=1$), retaining the optimizer state.
The optical phase permits changes beyond geometry matching to improve
the device response. Activating ALM then reduces rule violations while
continuing the same optical optimization. Gradients pass through the
EM material mapping and the frozen fabrication twin to update only
the planar mask.
The WDM rule size is 30\,nm on a 5\,nm grid, with $\rho=2\times10^5$;
the no-MRC ablation keeps $\chi_e=0$ throughout. Final binary-mask
legalization precedes GDS export. This final step removes residual
violations introduced by finite optimization and binary/polygon
conversion. The same legalized mask is used for nominal optical
evaluation and independent reference-fabrication verification.
We report optical performance before
legalization, before fabrication, and after independent Abbe--ViennaPS
fabrication and 3D finite-difference time-domain (FDTD) verification,
matching the stages in Table~\ref{tab:inverse_design}.

\section{Evaluation Results}
\label{sec:ExperimentalResults}
\begin{table*}[!t]
   \centering
   \caption{Evaluation of 3D digital twin predictions on raw and ILT-optimized patterns.
   MSE: mean squared error between predicted and reference post-etch material
   fractions, averaged over the full 3D volume; IoU: intersection over union (T, M, and B under IoU denote top, middle, and bottom physical depth thirds); GMSD: gradient
   magnitude similarity deviation. Arrows indicate the preferred direction.
   Mean is the arithmetic mean of the displayed results.}
   \label{tab:digital_twin}
   \begingroup
   \small
   \setlength{\tabcolsep}{2pt}
   \renewcommand{\arraystretch}{0.95}
   \setlength{\aboverulesep}{1.5pt}
   \setlength{\belowrulesep}{1.5pt}

   \resizebox{\textwidth}{!}{%
   \begin{tabular}{@{}cc|*{5}{c}|*{5}{c}|*{5}{c}|*{5}{c}@{}}
       \toprule
       \multirow{3}{*}{Platform} &
       \multirow{3}{*}{Test set} &
       \multicolumn{5}{c|}{Commercial model} &
       \multicolumn{5}{c|}{ConvLSTM~\cite{Shi2015ConvLSTM}} &
       \multicolumn{5}{c|}{Pix2Vox~\cite{Xie2019Pix2Vox}} &
       \multicolumn{5}{c}
           {\textbf{\name}} \\
       \cmidrule(lr){3-7}\cmidrule(lr){8-12}
       \cmidrule(lr){13-17}\cmidrule(l){18-22}
       & & MSE $\downarrow$ & \multicolumn{3}{c}{IoU $\uparrow$} & \multirow{2}{*}{GMSD $\downarrow$}
           & MSE $\downarrow$ & \multicolumn{3}{c}{IoU $\uparrow$} & \multirow{2}{*}{GMSD $\downarrow$}
           & MSE $\downarrow$ & \multicolumn{3}{c}{IoU $\uparrow$} & \multirow{2}{*}{GMSD $\downarrow$}
           & MSE $\downarrow$ & \multicolumn{3}{c}{IoU $\uparrow$} & \multirow{2}{*}{GMSD $\downarrow$} \\
       \cmidrule(lr){4-6}\cmidrule(lr){9-11}
       \cmidrule(lr){14-16}\cmidrule(lr){19-21}
       & & ($\times10^{-3}$) & T & M & B & & ($\times10^{-3}$) & T & M & B & & ($\times10^{-3}$) & T & M & B & & ($\times10^{-3}$) & T & M & B & \\
       \midrule
       \multirow{2}{*}{Si@$220$} & Raw
           & 10.43 & 0.95 & 0.98 & 0.93 & 0.33
           & 1.71 & 0.96 & 0.98 & 0.96 & 0.22
           & 2.11 & 0.97 & 0.98 & 0.98 & 0.24
           & \textbf{0.46} & {\textbf{0.98}} & {\textbf{0.99}} & {\textbf{0.99}} & \textbf{0.13} \\
        & ILT
           & 15.86 & 0.93 & 0.97 & 0.88 & 0.34
           & 3.22 & 0.95 & 0.97 & 0.94 & 0.23
           & 4.87 & 0.95 & 0.96 & 0.95 & 0.27
           & \textbf{1.01} & {\textbf{0.97}} & {\textbf{0.98}} & {\textbf{0.98}} & \textbf{0.16} \\
       \midrule
       \multirow{2}{*}{SiN@$600$} & Raw
            & 4.82 & 0.98 & 0.99 & 0.98 & 0.31
            & 1.84 & \textbf{0.99} & 0.99 & 0.97 & 0.24
            & 1.03 & 0.99 & \textbf{0.99} & \textbf{0.99} & 0.21
            & \textbf{0.62} & {0.98} & {\textbf{0.99}} & {\textbf{0.99}} & \textbf{0.15} \\
        & ILT
            & 7.27 & 0.97 & 0.98 & 0.98 & 0.32
            & 2.59 & \textbf{0.99} & 0.99 & 0.97 & 0.25
            & 2.04 & 0.98 & \textbf{0.99} & \textbf{0.99} & 0.23
            & \textbf{1.00} & {0.98} & {\textbf{0.99}} & {\textbf{0.99}} & \textbf{0.16} \\
       \midrule
       \multicolumn{2}{@{}c|}{Mean}
           & 9.60 & 0.96 & 0.98 & 0.94 & 0.33
           & 2.34 & 0.97 & 0.98 & 0.96 & 0.24
           & 2.51 & 0.97 & 0.98 & 0.98 & 0.24
           & \textbf{0.77} & \textbf{0.98} & \textbf{0.99} & \textbf{0.99} & \textbf{0.15} \\
       \multicolumn{2}{@{}c|}{Ratio}
           & 12.42 & 0.98 & 0.99 & 0.95 & 2.17
           & 3.03 & 0.99 & 0.99 & 0.97 & 1.57
           & 3.25 & 0.99 & 0.99 & 0.99 & 1.58
           & \textbf{1.00} & \textbf{1.00} & \textbf{1.00} & \textbf{1.00} & \textbf{1.00} \\
       \bottomrule
   \end{tabular}%
   }
   \endgroup
\end{table*}

\begin{table*}[!t]
    \centering
    \caption{Device-level evaluation of geometric and optical prediction
    fidelity. The reference columns report schematic and ideal-resist
    etching performance.
    $|S_{ij}|^2$ denotes normalized transmission power.
    For Bragg, $\lambda_c$ and $\mathrm{FWHM}$ are the midpoint
    and separation of the interpolated $T=0.5$ stopband edges.
    For PhC, $Q_{\mathrm{L}}$ denotes the loaded cavity quality factor,
    and $\lambda_c$ is the sampled resonance wavelength.
    For the power splitter, $T_{\mathrm{total}}$ is total output transmission
    and $T_{\mathrm{var}}$ is the variance among output-port transmissions.
    $T_{\mathrm{var}}$ values are reported in units of $10^{-3}$.}
    \label{tab:device_fidelity}
    \begingroup
    \small
    \setlength{\tabcolsep}{4pt}
    \renewcommand{\arraystretch}{1.05}
    \setlength{\aboverulesep}{1.5pt}
    \setlength{\belowrulesep}{1.5pt}

    \definecolor{fomTint}{HTML}{F2F2F2}
    \definecolor{schematicText}{HTML}{1B5E20}
    \definecolor{idealResistText}{HTML}{8B1A1A}
    \resizebox{\textwidth}{!}{%
    \begin{tabular}{@{}cc|>{\color{schematicText}}c>{\color{idealResistText}}c|
        *{2}{cc>{\columncolor{fomTint}}c|}cc
        >{\columncolor{fomTint}[\tabcolsep][0pt]}c@{}}
        \toprule
        \multirow{2}{*}{Device} &
        \multirow{2}{*}{FoM} &
        \multirow{2}{*}{Schematic} &
        \multirow{2}{*}{\shortstack{Ideal-resist\\etching}} &
        \multicolumn{3}{c|}{Commercial model} &
        \multicolumn{3}{c|}{Pix2Vox~\cite{Xie2019Pix2Vox}} &
        \multicolumn{3}{c}
            {\textbf{\name}} \\
        \cmidrule(lr){5-7}\cmidrule(lr){8-10}\cmidrule(l){11-13}
        & & & &
        \shortstack{MSE $\downarrow$\\($\times10^{-3}$)} & GMSD $\downarrow$ & \shortstack{Predicted FoM\\(relative error $\downarrow$)} &
        \shortstack{MSE $\downarrow$\\($\times10^{-3}$)} & GMSD $\downarrow$ & \shortstack{Predicted FoM\\(relative error $\downarrow$)} &
        \shortstack{MSE $\downarrow$\\($\times10^{-3}$)} & GMSD $\downarrow$ & \shortstack{Predicted FoM\\(relative error $\downarrow$)} \\
        \midrule

        \multirow{2}{*}{\shortstack[c]{Bragg\\grating}}
             & $\lambda_c$ & 1550.04 & 1561.36
            & \multirow{2}{*}{15.47} & \multirow{2}{*}{0.35} & 1548.38 (0.83\%)
            & \multirow{2}{*}{3.35} & \multirow{2}{*}{0.23} & 1560.70 (0.04\%)
            & & & 1559.09 (0.15\%) \\
             & $\mathrm{FWHM}$ & 57.18 & 47.51
            & & & 58.94 (24.05\%) & & & 44.37 (6.61\%)
            & \multirow{-2}{*}{2.22} & \multirow{-2}{*}{0.19} & 48.17 (1.38\%) \\\hline

        \multirow{2}{*}{\shortstack[c]{PhC\\cavity}}
             & $\lambda_c$ & 1550.00 & 1537.00
            & \multirow{2}{*}{13.55} & \multirow{2}{*}{0.37} & 1520.00 (1.11\%)
            & \multirow{2}{*}{2.71} & \multirow{2}{*}{0.24} & 1536.00 (0.07\%)
            & & & 1537.00 (0.00\%) \\
             & $Q_{\mathrm{L}}$ & 182.20 & 171.71
            & & & 228.22 (32.91\%) & & & 197.28 (14.89\%)
            & \multirow{-2}{*}{2.09} & \multirow{-2}{*}{0.20} & 185.66 (8.13\%) \\\hline

        \multirow{2}{*}{WDM}
            & $|S_{21}|^2$ & 0.75 & 0.71
            & \multirow{2}{*}{12.91} & \multirow{2}{*}{0.36} & 0.73 (3.49\%)
            & \multirow{2}{*}{1.45} & \multirow{2}{*}{0.22} & 0.75 (6.87\%)
            & & & 0.73 (3.66\%) \\
            & $|S_{31}|^2$ & 0.83 & 0.76
            & & & 0.82 (7.76\%) & & & 0.78 (2.41\%)
            & \multirow{-2}{*}{0.63} & \multirow{-2}{*}{0.14}
            & 0.75 (1.04\%) \\\hline

        \multirow{2}{*}{\shortstack[c]{Optical\\diode}}
            & $|S_{21}|^2$ & 0.89 & 0.82
            & \multirow{2}{*}{5.14} & \multirow{2}{*}{0.35}
            & 0.89 (8.61\%)
            & \multirow{2}{*}{0.67} & \multirow{2}{*}{0.19}
            & 0.84 (1.67\%)
            & & & 0.83 (0.87\%) \\
            & $|S_{12}|^2$ & 0.05 & 0.11
            & & & 0.04 (63.40\%) & & & 0.10 (11.88\%)
            & \multirow{-2}{*}{0.65} & \multirow{-2}{*}{0.17}
            & 0.11 (4.44\%) \\\hline

        \multirow{2}{*}{MDM}
            & $|S_{21}|^2$ & 0.95 & 0.95
            & \multirow{2}{*}{7.65} & \multirow{2}{*}{0.35}
            & 0.94 (0.42\%)
            & \multirow{2}{*}{1.07} & \multirow{2}{*}{0.20}
            & 0.95 (0.05\%)
            & & & 0.95 (0.06\%) \\
            & $|S_{31}|^2$ & 0.87 & 0.85
            & & & 0.83 (2.33\%) & & & 0.85 (0.61\%)
            & \multirow{-2}{*}{1.00} & \multirow{-2}{*}{0.18}
            & 0.85 (0.22\%) \\\hline

        \multirow{2}{*}{\shortstack[c]{Power\\splitter}}
            & $T_{\mathrm{total}}$ & 0.93 & 0.88
            & \multirow{2}{*}{7.88} & \multirow{2}{*}{0.34}
            & 0.91 (3.42\%)
            & \multirow{2}{*}{1.46} & \multirow{2}{*}{0.21}
            & 0.89 (0.95\%)
            & & & 0.90 (1.38\%) \\
            & $T_{\mathrm{var}}$ & 0.05 & 3.07
            & & & 1.89 (38.47\%) & & & 1.70 (44.63\%)
            & \multirow{-2}{*}{1.21} & \multirow{-2}{*}{0.18}
            & 2.19 (28.64\%) \\

        \midrule
        \multicolumn{2}{@{}c|}{Mean}
            & -- & --
            & 10.43 & 0.35 & 15.57\%
            & 1.79 & 0.22 & 7.56\%
            & \textbf{1.30} & \textbf{0.18} & \textbf{4.16\%} \\
        \bottomrule
    \end{tabular}%
    }
    \endgroup
\end{table*}

\begin{table}[!t]
   \centering
   \caption{Ablation study of the contour profile and local residual
   on the 220\,nm silicon platform.}
   \label{tab:model_ablation}
   \begingroup
   \footnotesize
   \setlength{\tabcolsep}{2.5pt}
   \renewcommand{\arraystretch}{0.95}
   \setlength{\aboverulesep}{1.5pt}
   \setlength{\belowrulesep}{1.5pt}
   \resizebox{\columnwidth}{!}{%
   \begin{tabularx}{\columnwidth}{@{}c
       >{\hsize=1.2\hsize\linewidth=\hsize}Y
       >{\hsize=1.1\hsize\linewidth=\hsize}Y
       Y Y
       >{\hsize=0.8\hsize\linewidth=\hsize}Y
       >{\hsize=0.9\hsize\linewidth=\hsize}Y@{}}
       \hline
       \multirow{2}{*}{ID} &
       \multicolumn{2}{c}{Technique} &
       \multirow{2}{*}{Test set} &
       \multicolumn{3}{c}{Metrics} \\
       \cmidrule(lr){2-3}\cmidrule(l){5-7}
       & \shortstack{Contour\\[-1.5pt]Profile}
       & \shortstack{Local\\[-1.5pt]residual}
       & & \shortstack{MSE $\downarrow$\\[-1.5pt]($\times10^{-3}$)}
       & IoU $\uparrow$
       & GMSD $\downarrow$ \\
       \hline
       \multirow{2}{*}{1}
       & \multirow{2}{*}{\shortstack[c]{Direct\\[-1.5pt]fraction}}
       & \multirow{2}{*}{--} & Raw
       & 0.73 & 0.99 & 0.15 \\
       & & & ILT
       & 1.29 & 0.98 & 0.17 \\
       \hline
       \multirow{2}{*}{2}
       & \multirow{2}{*}{\ding{51}}
       & \multirow{2}{*}{} & Raw
       & 1.30 & 0.97 & 0.23 \\
       & & & ILT
       & 2.54 & 0.95 & 0.25 \\
       \hline
       \multirow{2}{*}{3}
       & \multirow{2}{*}{\ding{51}}
       & \multirow{2}{*}{\ding{51}} & Raw
       & \textbf{0.48} & \textbf{0.99} & \textbf{0.13} \\
       & & & ILT
       & \textbf{1.02} & \textbf{0.98} & \textbf{0.16} \\
       \hline
   \end{tabularx}%
   }
   \endgroup
\end{table}

\begin{table*}[!t]
    \centering
    \caption{\small Photonic inverse fabrication results.
    Pre-fab/Post-fab denote performance before/after virtual fabrication
    of the original mask. FoMs follow Table~\ref{tab:device_fidelity};
    wavelengths and FWHM are in nm, and $T_{\mathrm{var}}$ in units of $10^{-3}$.
    RMSE measures silicon-fraction error against the $7^\circ$ sidewall design target;
    $\mathrm{RMSE}_T$ measures transmission-spectrum error.
    Parentheses give absolute relative errors to Pre-fab.
    Mean reports arithmetic averages of geometry RMSE across devices and
    relative FoM errors across entries.}
    \label{tab:inverse_fabrication}
    \begingroup
    \footnotesize
    \setlength{\tabcolsep}{2pt}
    \renewcommand{\arraystretch}{0.95}
    \setlength{\aboverulesep}{1.5pt}
    \setlength{\belowrulesep}{1.5pt}
    \definecolor{iftFoMTint}{HTML}{F2F2F2}
    \newcommand{\iftRMSEhead}{$\mathrm{RMSE}$}
    \resizebox{\textwidth}{!}{%
    \begin{tabularx}{\textwidth}{@{}cc|
        >{\hsize=0.7\hsize\linewidth=\hsize}Y
        >{\hsize=1.5\hsize\linewidth=\hsize}Y|
        *{3}{>{\hsize=0.6\hsize\linewidth=\hsize}Y
        >{\hsize=1.35\hsize\linewidth=\hsize\columncolor{iftFoMTint}}Y|}
        >{\hsize=0.6\hsize\linewidth=\hsize}Y
        >{\hsize=1.35\hsize\linewidth=\hsize\columncolor{iftFoMTint}[\tabcolsep][0pt]}Y@{}}
        \toprule
        \multirow{2}{*}{\shortstack[c]{Photonic\\[-1.5pt]devices}} &
        \multirow{2}{*}{FoM} &
        \multicolumn{2}{c}{\shortstack{Device\\FoM}} &
        \multicolumn{2}{|c|}{\shortstack{2DIFT\\(w/o etching)}} &
        \multicolumn{2}{c|}{\shortstack{2DIFT\\(\name)}} &
        \multicolumn{2}{c|}{\shortstack{3DIFT\\(Commercial model)}} &
        \multicolumn{2}{c}
            {\shortstack{\textbf{3DIFT}\\\textbf{(\name)}}} \\
        \cmidrule(lr){3-4}\cmidrule(lr){5-6}\cmidrule(lr){7-8}
        \cmidrule(lr){9-10}\cmidrule(l){11-12}
        & & Pre-fab & Post-fab
            & \iftRMSEhead & \shortstack{Post-fab FoM\\[-1.5pt]{\scriptsize (relative error $\downarrow$)}}
            & \iftRMSEhead & \shortstack{Post-fab FoM\\[-1.5pt]{\scriptsize (relative error $\downarrow$)}}
            & \iftRMSEhead & \shortstack{Post-fab FoM\\[-1.5pt]{\scriptsize (relative error $\downarrow$)}}
            & \iftRMSEhead & \shortstack{Post-fab FoM\\[-1.5pt]{\scriptsize (relative error $\downarrow$)}} \\
        \midrule
        \multirow{3}{*}{\shortstack[c]{Bragg\\grating}}
            & $\lambda_c$ & 1553.06 & \mbox{1598.83 {\scriptsize (2.95\%)}}
            & \multirow{3}{*}{0.08} & \mbox{1566.80 {\scriptsize (0.88\%)}}
            & \multirow{3}{*}{0.06} & \mbox{1556.95 {\scriptsize (0.25\%)}}
            & \multirow{3}{*}{0.08} & \mbox{1561.63 {\scriptsize (0.55\%)}}
            & & \mbox{1557.40 {\scriptsize (0.28\%)}} \\
            & $\mathrm{FWHM}$ & 59.24 & \mbox{3.74 {\scriptsize (93.69\%)}}
            & & \mbox{47.08 {\scriptsize (20.53\%)}} & & \mbox{55.53 {\scriptsize (6.26\%)}} & & \mbox{47.82 {\scriptsize (19.29\%)}} & & \mbox{55.70 {\scriptsize (5.99\%)}} \\
            & $\mathrm{RMSE}_T$ & -- & 0.61
            & & 0.32 & & 0.11 & & 0.23
            & \multirow{-3}{*}{0.06} & 0.12 \\\hline
        \multirow{3}{*}{\shortstack[c]{PhC\\cavity}}
            & $Q_{\mathrm{L}}$ & 522.14 & \mbox{667.04 {\scriptsize (27.75\%)}}
            & \multirow{3}{*}{0.07} & \mbox{182.48 {\scriptsize (65.05\%)}}
            & \multirow{3}{*}{0.06} & \mbox{44.95 {\scriptsize (91.39\%)}}
            & \multirow{3}{*}{0.07} & \mbox{184.25 {\scriptsize (64.71\%)}}
            & & \mbox{570.57 {\scriptsize (9.28\%)}} \\
            & $\lambda_c$ & 1549.00 & \mbox{1523.50 {\scriptsize (1.65\%)}}
            & & \mbox{1543.00 {\scriptsize (0.39\%)}} & & \mbox{1549.50 {\scriptsize (0.03\%)}} & & \mbox{1538.50 {\scriptsize (0.68\%)}} & & \mbox{1553.50 {\scriptsize (0.29\%)}} \\
            & $\mathrm{RMSE}_T$ & -- & 0.25
            & & 0.34 & & 0.19 & & 0.32
            & \multirow{-3}{*}{0.05} & 0.07 \\\hline
        \multirow{2}{*}{\shortstack[c]{Optical\\[-1.5pt]diode}}
            & $|S_{21}|^2$ & 0.90 & \mbox{0.57 {\scriptsize (36.94\%)}}
            & \multirow{2}{*}{0.04} & \mbox{0.81 {\scriptsize (9.93\%)}}
            & \multirow{2}{*}{0.03} & \mbox{0.85 {\scriptsize (5.25\%)}}
            & \multirow{2}{*}{0.04} & \mbox{0.84 {\scriptsize (6.47\%)}}
            & & \mbox{0.87 {\scriptsize (3.01\%)}} \\
            & $|S_{12}|^2$ & 0.04 & \mbox{0.35 {\scriptsize (751.22\%)}}
            & & \mbox{0.13 {\scriptsize (207.32\%)}} & & \mbox{0.09 {\scriptsize (129.27\%)}} & & \mbox{0.10 {\scriptsize (141.46\%)}}
            & \multirow{-2}{*}{0.03} & \mbox{0.07 {\scriptsize (73.17\%)}} \\\hline
        \multirow{2}{*}{\shortstack[c]{Power\\[-1.5pt]splitter}}
            & $T_{\mathrm{total}}$ & 0.92 & \mbox{0.80 {\scriptsize (13.28\%)}}
            & \multirow{2}{*}{0.05} & \mbox{0.88 {\scriptsize (4.46\%)}}
            & \multirow{2}{*}{0.05} & \mbox{0.89 {\scriptsize (3.37\%)}}
            & \multirow{2}{*}{0.05} & \mbox{0.90 {\scriptsize (2.07\%)}}
            & & \mbox{0.92 {\scriptsize (0.11\%)}} \\
            & $T_{\mathrm{var}}$ & 1.62 & \mbox{53.77 {\scriptsize (3217.03\%)}}
            & & \mbox{4.44 {\scriptsize (173.97\%)}} & & \mbox{24.40 {\scriptsize (1405.49\%)}} & & \mbox{3.09 {\scriptsize (90.75\%)}}
            & \multirow{-2}{*}{0.04} & \mbox{0.39 {\scriptsize (75.88\%)}} \\\hline
        \multirow{2}{*}{WDM}
            & $|S_{21}|^2$ & 0.77 & \mbox{0.08 {\scriptsize (90.23\%)}}
            & \multirow{2}{*}{0.08} & \mbox{0.46 {\scriptsize (40.63\%)}}
            & \multirow{2}{*}{0.08} & \mbox{0.48 {\scriptsize (37.37\%)}}
            & \multirow{2}{*}{0.08} & \mbox{0.58 {\scriptsize (24.48\%)}}
            & & \mbox{0.74 {\scriptsize (3.91\%)}} \\
            & $|S_{31}|^2$ & 0.84 & \mbox{0.28 {\scriptsize (66.51\%)}}
            & & \mbox{0.67 {\scriptsize (20.26\%)}} & & \mbox{0.70 {\scriptsize (16.33\%)}} & & \mbox{0.74 {\scriptsize (12.04\%)}}
            & \multirow{-2}{*}{0.07} & \mbox{0.79 {\scriptsize (6.08\%)}} \\
        \midrule
        \multicolumn{2}{@{}c|}{Mean}
            & -- & 120.47\%
            & 0.06 & 41.05\%
            & 0.06 & 32.17\%
            & 0.06 & 30.19\%
            & 0.05 & 11.35\% \\
        \bottomrule
    \end{tabularx}%
    }
    \endgroup
\end{table*}

\begin{table}[!t]
    \centering
    \caption{
    \small WDM transmission under 3D FAID with different initialization and mask-rule-check (MRC) settings, evaluated before legalization (Pre-legal), after legalization (Pre-fab), and after reference fabrication (Post-fab).
    }
    \label{tab:inverse_design}
    \begingroup
    \footnotesize
    \setlength{\tabcolsep}{1.5pt}
    \renewcommand{\arraystretch}{0.95}
    \setlength{\aboverulesep}{1.5pt}
    \setlength{\belowrulesep}{1.5pt}
    \resizebox{\columnwidth}{!}{%
    \begin{tabular}{@{}cc|*{3}{c}|*{3}{c}@{}}
        \toprule
        \multirow{2}{*}{Setting} &
        \multirow{2}{*}{FoM} &
        \multicolumn{3}{c|}{3D FAID from scratch} &
        \multicolumn{3}{c}{ID $\rightarrow$ 3D IFT $\rightarrow$ 3D FAID} \\
        \cmidrule(lr){3-5}\cmidrule(l){6-8}
        & & Pre-legal & Pre-fab & Post-fab
            & Pre-legal & Pre-fab & Post-fab \\
        \midrule
        \multirow{2}{*}{\shortstack[c]{w/o\\[-1.5pt]MRC loss}}
            & $|S_{21}|^2$ & 0.48 & 0.45 & 0.39 & 0.82 & 0.77 & 0.73 \\
            & $|S_{31}|^2$ & 0.68 & 0.65 & 0.61 & 0.85 & 0.82 & 0.80 \\
        \midrule
        \multirow{2}{*}{\shortstack[c]{w/\\[-1.5pt]MRC loss}}
            & $|S_{21}|^2$ & 0.46 & 0.47 & 0.46 & 0.81 & 0.80 & 0.76 \\
            & $|S_{31}|^2$ & 0.66 & 0.66 & 0.63 & 0.84 & 0.84 & 0.83 \\
        \bottomrule
    \end{tabular}%
    }
    \endgroup
\end{table}

We evaluate \name in terms of post-etch 3D geometry prediction accuracy,
optical prediction fidelity, and fabrication-aware optimization.
Experiments use a Linux server with a 64-core AMD EPYC 9554 CPU and four
NVIDIA RTX PRO 6000 Blackwell GPUs.

\subsection{Experimental Setup}
\label{sec:fable_setup}
\noindent\textbf{Virtual fabrication.}
Reference geometries are generated using Abbe lithography in
TorchLitho~\cite{Chen2024TorchLitho}, followed by resist projection and
ViennaPS etching~\cite{Reiter2025ViennaPS}. We consider a 220\,nm Si film
and a 600\,nm SiN film with separate process settings. Silicon uses the
SF$_6$/O$_2$ etching model, while SiN uses a fluorocarbon etching simulation.
Under these process settings, Si exhibits more complex, nonlinear
sidewall profiles, whereas SiN exhibits approximately linear taper.

\begin{figure}[t]
    \centering
    \includegraphics[width=\columnwidth]{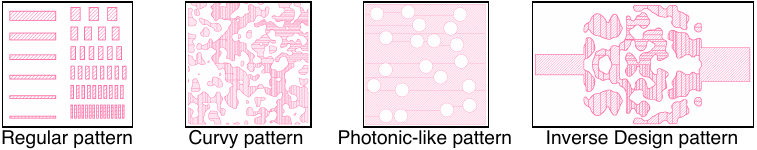}
    \caption{Representative patterns: regular, curvy random, photonic-like,
    and inverse-designed layouts (left to right).}
    \label{fig:fable_dataset}
\end{figure}

\noindent\textbf{Dataset and training.}
The dataset combines regular motifs, curvilinear random patterns, and
photonic-like layouts to cover isolated features, dense neighborhoods,
and device-relevant boundaries. Figure~\ref{fig:fable_dataset} shows
representative pattern families and an inverse-designed device layout.
For each platform, 32 source layouts, ranging from $2\times2$ to
$10\times10\,\mu\mathrm{m}^2$, are partitioned into 26 training
and 6 validation layouts. The training layouts are divided into
800 patches for model training. The \textbf{Raw}
evaluation set contains 16 additional layouts, while the \textbf{ILT}
set contains 90 ILT masks corrected by Hopkins model.
The latter probes the distribution shift encountered during mask
correction. Models are trained for 15 epochs with a
material-fraction MSE objective. Neural heads use AdamW with initial
learning rate $10^{-3}$.

\noindent\textbf{Baselines and input conditions.}
The \textbf{commercial model} is a compact geometric etch model with prescribed
sidewall structure and fitted bias/profile parameters, representing the
layer-construction approach.
\textbf{ConvLSTM}~\cite{Shi2015ConvLSTM} reconstructs the depth sequence with convolutional
recurrent states. \textbf{Pix2Vox} denotes the single-view volumetric
reconstruction baseline adapted from image-to-voxel
modeling~\cite{Xie2019Pix2Vox}. All methods share the same optical SOCS frontend and layout splits.
We compare their 3D post-etch geometry reconstruction accuracy.

\noindent\textbf{Metrics and optical references.}
We report full-volume fraction MSE, fractional intersection over union
(IoU) in the top, middle, and bottom physical depth thirds, and 3D
gradient magnitude similarity deviation (GMSD) near reference sidewalls.
Fractional IoU pools the minimum and maximum of the two material
fractions without binarizing interface cells. Lower GMSD indicates
closer agreement of spatial gradient magnitudes under the same metric
settings. Device evaluation additionally measures transmission spectra,
stopband width, resonance wavelength, loaded quality factor, and
port-resolved power as appropriate. Prediction fidelity uses the
ideal-resist etching reference in Table~\ref{tab:device_fidelity}. IFT
reports geometry root mean squared error (RMSE) and compares the optical
response after lithography and etching with the pre-fabrication design.

\subsection{Accuracy of the 3D Digital Twin}
\label{sec:fable_forward_results}
Table~\ref{tab:digital_twin} shows that \name reconstructs post-etch
3D geometries with higher fidelity, achieving the lowest material-fraction
MSE and GMSD on both platforms and both test sets. Across the four
evaluations, its mean MSE is $0.77\times10^{-3}$, representing
$12.42\times$, $3.03\times$, and $3.25\times$ reductions relative to the
commercial model, ConvLSTM, and Pix2Vox, respectively. Its mean GMSD is
0.15, compared with 0.33 for the commercial model and 0.24 for both neural
baselines, indicating closer agreement in volumetric material occupancy
and sidewall structure.

The 220\,nm Si benchmark is more challenging because pattern-density
effects produce nonlinear sidewalls, particularly near the bottom,
whereas 600\,nm SiN exhibits simpler, approximately linear taper.
Prediction accuracy decreases slightly on ILT-optimized masks, yet
\name retains the lowest MSE and GMSD on both platforms, demonstrating
consistent geometric fidelity after mask optimization.

\subsection{Device-Level Geometric and Optical Fidelity}
\label{sec:fable_optical_fidelity}
Table~\ref{tab:device_fidelity} shows that \name achieves higher optical
fidelity, with a mean absolute relative FoM error of 4.16\%, versus 15.57\% for
the commercial model and 7.56\% for Pix2Vox. Its Bragg FWHM error is
1.38\%, compared with 24.05\% and 6.61\%, respectively.

Optical performance remains sensitive to local geometry errors that
perturb confinement and coupling. For example, Pix2Vox's PhC geometry
MSE is only $2.71\times10^{-3}$, yet its $Q_{\mathrm L}$ error is 14.89\%.
Geometry metrics alone therefore cannot fully characterize optical
fidelity. \name's accuracy in both geometry and optical response
supports its use in fabrication-aware optimization.

\subsection{Ablation of the Etch Representation}
\label{sec:fable_ablation}
Table~\ref{tab:model_ablation} ablates the contour profile and local
residual on 220\,nm Si using Hopkins-generated resist inputs.
Averaged over Raw and ILT, adding the local residual reduces MSE by
60.9\% and GMSD by 39.6\% relative to the contour-only model.
The complete model also lowers mean MSE by 25.7\% relative to direct
fraction prediction while matching its reported IoU, supporting the
combination of a contour prior and local corrections.

\subsection{Photonic Inverse Fabrication}
\label{sec:fable_ift_results}
\begin{figure}[t]
    \centering
    \includegraphics[width=\columnwidth]{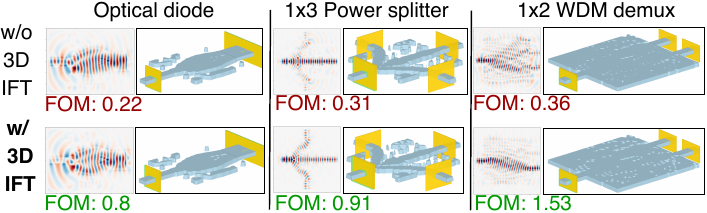}
    \caption{Post-fabrication optical fields and 3D geometries without
    (top) and with (bottom) 3D inverse fabrication (IFT) for an optical
    diode, a $1\times3$ power splitter, and a $1\times2$ WDM demultiplexer.
    Mask correction improves the post-fabrication optical FoMs of all
    three devices.}
    \label{fig:fable_layout3d}
\end{figure}

We evaluate 3D inverse fabrication (IFT) by optimizing masks to recover target geometries with $7^\circ$ sidewalls after fabrication.
We compare lithography-only 2D IFT (i.e., ILT), 2D IFT targeting \name's predicted 125\,nm slice, and full-volume 3D IFT using either a commercial fabrication model or \name.
The 3D objectives minimize voxel-wise geometry error (Eq.~\ref{eq:fable_ift}), with all methods using 100 optimization epochs and identical MRC regularization.
Final masks are independently evaluated through reference virtual fabrication and 3D FDTD simulation.

Table~\ref{tab:inverse_fabrication} shows that \name-based 3D IFT achieves
the lowest mean geometry RMSE of 0.05, versus 0.06 for all three baselines.
Its mean relative FoM error, excluding $T_{\mathrm{var}}$, is 11.35\%,
compared with 41.05\% for lithography-only 2D IFT, 32.17\% for 2D IFT
using \name, and 30.19\% for 3D IFT using the commercial model.
This improvement demonstrates that volumetric fabrication accuracy translates into substantially better recovery of optical functionality.

Figure~\ref{fig:fable_layout3d} compares post-fabrication geometries and optical fields without and with 3D IFT. Without correction, small features can disappear, top features can be overetched, and holes can remain filled with residual material. The device-specific FoMs improve from 0.22 to 0.80 for the optical diode, from 0.31 to 0.91 for the power splitter, and from 0.36 to 1.53 for the WDM, demonstrating functional recovery across different devices.

\begin{figure}[t]
    \centering
    \includegraphics[width=\columnwidth]{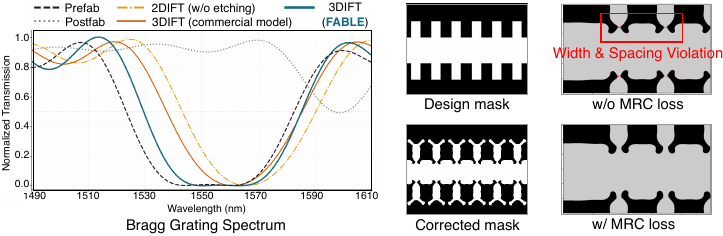}
    \caption{\small Bragg-grating inverse fabrication.
    \emph{Left}: transmission spectra (3D FDTD) before and after mask correction.
    \emph{Center}: design and corrected masks.
    \emph{Right}: mask details without and with mask-rule-check (MRC) loss;
    The red box highlights width and spacing violations.}
    \label{fig:fable_bragg_spectra}
\end{figure}

The comparisons highlight two requirements for effective inverse fabrication.
First, \emph{planar correction cannot resolve depth-dependent sidewall geometry}: 2D IFT yields a PhC cavity $Q_{\mathrm L}$ of 44.95 against the target 522.14, while \name-based 3D IFT recovers 570.57.
Second, \emph{full-volume optimization requires an accurate fabrication model}, as the commercial model yields weaker correction despite using the same 3D objective (Tables~\ref{tab:digital_twin} and~\ref{tab:device_fidelity}).
The Bragg spectra in Fig.~\ref{fig:fable_bragg_spectra} further illustrate this functional recovery.

\subsection{Synergistic 3D IFT and 3D MRC-Regularized FAID}
\label{sec:fable_faid_results}
Although 3D IFT compensates for fabrication-induced geometric distortions, residual optical performance loss motivates further optimization directly against the post-fabrication optical response.
We evaluate \name-assisted 3D FAID on a WDM device using two optimization strategies: direct optimization from scratch and refinement of a 3D IFT-corrected mask, each with and without mask-rule-check (MRC) regularization.
Table~\ref{tab:inverse_design} reports optical transmission before legalization, after legalization, and after reference fabrication to assess whether the optimized performance survives manufacturing.

With MRC regularization, 3D IFT initialization significantly improves post-fab transmissions.
This advantage highlights the difficulty of directly optimizing high-dimensional masks through the nonconvex inverse design parametrized by the mask-to-post-fab digital twin.
By first recovering a fabrication-compensated 3D geometry, IFT supplies a physically meaningful initialization that facilitates subsequent FAID.
MRC further improves post-fabrication transmissions under both settings, demonstrating the importance of mask regularization for preserving optical performance through fabrication.
All reported gains are verified on legalized masks using independent fabrication and optical simulations.

\section{Conclusion}
\label{sec:Conclusion}

We presented \name, a physics-guided fabrication learning framework for
fabrication-native photonic design. Its differentiable digital twin
predicts post-fabrication 3D geometry for inverse fabrication and optical
optimization. Across Si and SiN, \name reduces geometry prediction error
by up to 95.6\% over compact models and 79.2\% over neural baselines.
Reference-verified 3D IFT reduces volumetric error by 21.1\% and restores
optical functionality, advancing 3D photonic DFM for improved
post-fabrication performance.

\clearpage
\microtypesetup{expansion=false}
\flushend
\footnotesize
\bibliographystyle{IEEEtran}
\bibliography{references}
\end{document}